%% file: paper.tex
\documentclass[journal]{IEEEtran}
\usepackage[T1]{fontenc}
\usepackage{amsmath,amsthm,newtxtext,newtxmath,booktabs,tikz,microtype}
\usepackage[hidelinks,pdfauthor={Rethna Pulikkoonattu},pdftitle={Two Matching Queries for the Shannon Capacity of the Seven-Cycle Graph C7}]{hyperref}
\newtheorem{prop}{Proposition}
\newtheorem{lem}[prop]{Lemma}
\newcommand{\tar}{3.25885212577686563}
\newcommand{\prev}{3.2588521256608499}
\newcommand{\capc}{\Theta(C_7)}
\newcommand{\repo}{https://github.com/geekymode/shannon_capacity_graph_c7/tree/76765221e3b5dae32a3b039676381d6d0dfdece1}
\begin{document}
\title{Two Matching Queries for the Shannon Capacity of\\the Seven-Cycle Graph $C_7$}
\author{Rethna Pulikkoonattu}
\markboth{Draft, December 2026}{Pulikkoonattu: Matching Queries for the Seven-Cycle}
\maketitle
\begin{abstract}
We study how the choice of partners in a recursive code affects a lower bound on the zero-error Shannon capacity of $C_7$. We change two of the 46 coupled requests in the matching construction of~\cite{ah}, preserving the local widths and the library of component codes. After reoptimizing the ordinary policies and restoring exact balance, we obtain a certificate at $t=\tar$, an increase of $1.1601573\times10^{-10}$ over our preceding target. An exact comparison reveals that every local relative gain in the revised certificate is smaller than every such gain in the preceding one. Both pass the required margin. We explain this distinction, give a finite reduction from separated partial codes to capacity, and specify the counting estimate on which the proposed strict bound depends.
\end{abstract}
\section{Introduction}
Suppose a sender can transmit any of seven symbols, labeled $0,1,\ldots,6$. Each time the sender transmits a symbol, the receiver sees either that symbol or the next one around a circle. After 6 comes 0. The sender and receiver know this rule, but neither can predict which of the two outputs will occur. How many different messages can the sender communicate with certainty?

\subsection{One use of the channel}
If the receiver sees 1, the sender could have sent 0 or 1. Using these two inputs for different messages risks an error. Now suppose the sender agrees to use only the inputs $0,2,4$. Their possible outputs are
\[
 0\longrightarrow\{0,1\},\quad
 2\longrightarrow\{2,3\},\quad
 4\longrightarrow\{4,5\}.
\]
The sets are disjoint. Every possible observation identifies exactly one of the three messages.

A picture captures the entire rule. Draw a vertex for each input and join two different inputs by an edge if they can produce a common output. The result is the \emph{confusability graph}. Here the edges join consecutive symbols, including 6 and 0, so the graph is a cycle of length seven, denoted by $C_7$.

A set of vertices with no edge between any two of them is called an \emph{independent set}. Its largest possible size in a graph $G$ is the \emph{independence number} $\alpha(G)$. In Fig.~\ref{fig:codes}(a), the three filled vertices form such a set. Four selected vertices would need at least four unselected vertices to separate them around the circle. There are only seven vertices, so $\alpha(C_7)=3$.

\subsection{Two uses of the channel}
Using the three symbols above twice gives $3\times3=9$ possible messages. But the sender can also assign a whole pair of symbols to each message. We call each pair a \emph{codeword} and the collection of codewords a \emph{code}. The receiver only needs to distinguish the complete codewords. For example, the first letters of $00$ and $14$ can both produce 1, but the second letters have disjoint output sets $\{0,1\}$ and $\{4,5\}$.

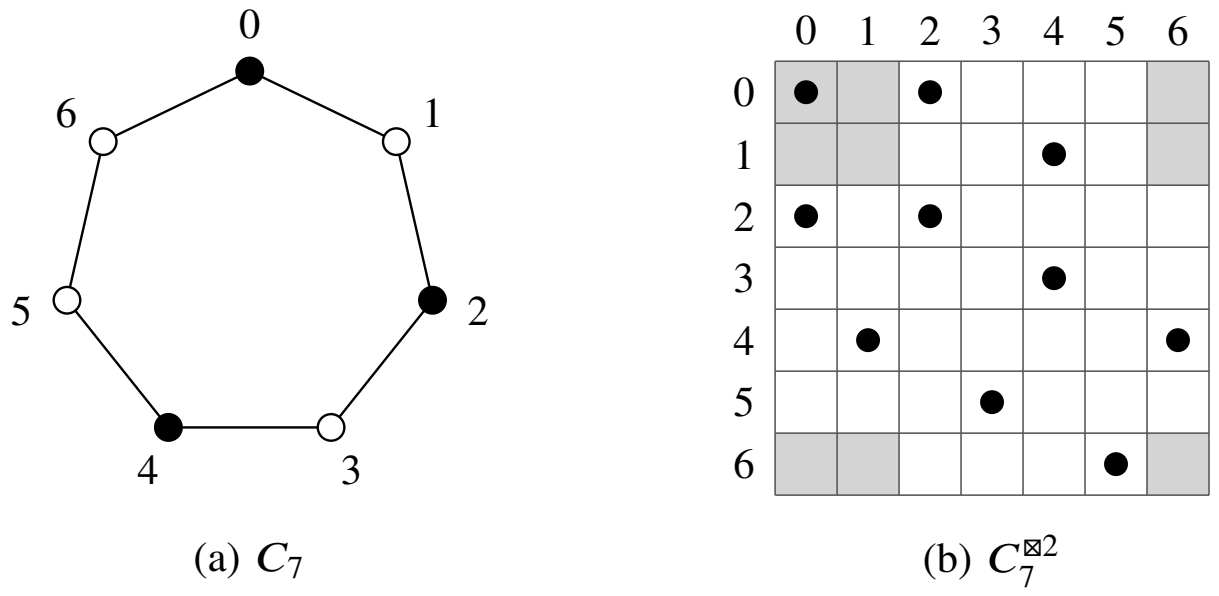
\begin{figure}[!ht]
\centering
\begin{tikzpicture}[font=\footnotesize,line width=.45pt]
\foreach \i in {0,...,6}{
 \coordinate (v\i) at ({90-360*\i/7}:1.24);
 \node at ({90-360*\i/7}:1.55){$\i$};}
\draw (v0)--(v1)--(v2)--(v3)--(v4)--(v5)--(v6)--cycle;
\foreach \i in {0,...,6}{\draw[fill=white] (v\i) circle(2.5pt);}
\foreach \i in {0,2,4}{\fill (v\i) circle(2.5pt);}
\begin{scope}[shift={(3.68,1.1)},x=.41cm,y=-.41cm]
\foreach \i in {0,1,6}{\foreach \j in {0,1,6}{
\fill[black!17] (\i-.5,\j-.5) rectangle ++(1,1);}}
\foreach \i in {0,...,6}{
\node at (-1,\i){$\i$};\node at (\i,-1){$\i$};}
\foreach \i in {-.5,.5,...,6.5}{
\draw[black!65,line width=.3pt] (\i,-.5)--(\i,6.5) (-.5,\i)--(6.5,\i);}
\foreach \i/\j in {0/0,0/2,1/4,2/0,2/2,3/4,4/1,4/6,5/3,6/5}{
\fill (\j,\i) circle(2.25pt);}
\end{scope}
\node at (0,-2){(a) $C_7$};
\node at (4.91,-2){(b) $C_7^{\boxtimes 2}$};
\end{tikzpicture}
\caption{Filled vertices give independent sets of size three and ten. In (b), rows and columns index the first and second letters. Shading marks the closed neighborhood of $(0,0)$, including the wraparound cells.}
\label{fig:codes}
\end{figure}

Figure~\ref{fig:codes}(b) gives a code with \emph{ten} messages. To check it, consider any two dots. If their rows are neither equal nor neighbors on the cycle, the first symbol distinguishes them. Otherwise their columns must be separated by at least two steps around the cycle. This holds even across the boundary. The dot in row 6 is in column 5, which is two steps from column 0 and three from column 2 in row 0. Thus every pair can be distinguished in at least one position.

\subsection{The Shannon Capacity of a Graph}
Let $M_n$ be the largest number of messages that can be distinguished with certainty using $n$ transmissions. We assume the channel acts independently on each symbol and the sender receives no feedback. A code of size $M_n$ can be repeated $k$ times to send $M_n^k$ messages in $nk$ uses. Its effective growth factor per use is therefore $M_n^{1/n}$. Our two-use example gives $\sqrt{10}\approx3.162$, already larger than three.

Shannon's zero-error problem~\cite{shannon} asks how large this growth factor can become when we allow any block length. For a graph $G$, form a new graph whose vertices are length-$n$ words. Join two distinct words if, in every position, their letters are equal or joined by an edge of $G$. This graph is called the \emph{strong power} $G^{\boxtimes n}$. An edge means that a common output sequence is possible. Hence $M_n=\alpha(G^{\boxtimes n})$, and the \emph{Shannon capacity of the graph} is
\[
 \Theta(G)=\sup_{n\ge1} M_n^{1/n}
          =\lim_{n\to\infty} M_n^{1/n}.
\]
The limit follows from $M_{m+n}\ge M_m M_n$, since we can concatenate codes of lengths $m$ and $n$.

The zero-error rate in bits per use is $\log_2\Theta(G)$. Ordinary channel capacity allows a decoding error probability that tends to zero as the block length grows. For that question the probabilities of the outputs matter. For zero error, even a very unlikely common output rules out a pair of codewords.

\subsection{The open problem for the seven-cycle}
The exact value of $\capc$ remains unknown. A single code gives a lower bound. An upper bound must control every block length. Lov\'asz~\cite{lovasz} proved the upper bound
\[
 \capc\le\frac{7\cos(\pi/7)}{1+\cos(\pi/7)}\approx3.31767.
\]
The challenge on the lower-bound side is to find a way to keep the advantage of coding several symbols together as the blocks grow.
\subsection{From finite packings to recursive constructions}
Terence Tao proposed a crowdsourced repository for tracking optimization constants in January 2026~\cite{tao}. The resulting project, \emph{Optimization Constants in Mathematics}, maintains a history of bounds for the seven-cycle under entry 9a~\cite{tracker}. Its chronology helps distinguish two ways of improving a rate, by finding a larger code at a fixed length or by changing how codes combine across lengths.

Polak and Schrijver~\cite{ps} constructed 367 words in five uses. Concatenating two copies yields $367^2=134\,689$ words in ten uses. Nathaniel Itty, Christopher D. Rosin, Chase Carstensen and Daniel Reichman~\cite{itty} obtained $134\,753$ words at that same length, a gain of 64. Yu Gao~\cite{gao} recast their construction as a recursive product that combines components of different dimensions. Pjotr Buys, Sven Polak and Jeroen Zuiddam~\cite{bpz} extended the recursive approach and verified a lower bound of $3.258805369885\ldots$ in Lean.

Ravi Tandon~\cite{tandon} explains how auxiliary sets carried through a recursion can distinguish intermediate constructions of comparable size. We investigate a related choice in the matching framework~\cite{ah}. In this framework, smaller codes offer positions that other codes can use. Each request must be matched to an available position of the right type. Changing a partner can therefore affect how many larger codes we can assemble, even when the lengths of the smaller codes stay fixed. Our contribution is a particular pair of substitutions, the accompanying balanced plan, and an analysis of its margins. The underlying construction and its finite realization argument appear in~\cite{ah}.

\subsection*{Main claim and its status}
Subject to the finite matching estimate in Proposition~\ref{conditional}, the proposed bound is
\[
 \boxed{\capc>\tar}.
\]
Sections III and IV describe the substitutions and the exact certificate. Section V compares the two plans directly. Section VI separates the counting hypothesis from the deduction of a strict capacity bound. Section~\ref{sec:lean} specifies which steps Lean verifies.

\section{From finite codes to partial words}
The ten codewords in Fig.~\ref{fig:codes}(b) specify both letters. In a longer code, two messages may already be distinguishable before all their letters are specified. Can we leave some positions free and use them to encode further information? The following lemma makes that idea precise.

For symbols $a,b\in\{0,\ldots,6\}$ write $\delta(a,b)=\min\{|a-b|,7-|a-b|\}$ for the shorter distance around the cycle. Write $[n]=\{1,\ldots,n\}$.
\subsection{A conversion lemma}
A partial word fixes letters on a subset of $[n]$. A family $\mathcal P$ is separated if each distinct pair has a common fixed coordinate with cyclic distance at least two. Write $d_i$ for the number of fixed letters of member $i$ and $W_{\mathcal P}(t)=\sum_i t^{-d_i}$.
\begin{lem}\label{conversion}
If $n\ge1$, $t>1$ and $W_{\mathcal P}(t)>1$ for a finite separated family, then $\capc>t$.
\end{lem}
\begin{proof}
An empty support would force a singleton of weight one. By continuity choose $q>t$ with $\sum_i q^{-d_i}>1$. Put $A_m=\alpha(C_7^{\boxtimes m})$ and $A_0=1$. For $m\ge n$, fix member $i$ in the first $n$ positions and place a code of size $A_{m-d_i}$ in all remaining positions in increasing order. Separation permits the union over $i$, so $A_m\ge\sum_i A_{m-d_i}$. Inductively $A_m\ge q^{m-n}$, since this holds for $m<n$ and the recurrence multiplies the proposed lower bound by at least $\sum_i q^{-d_i}$. Taking roots gives $\capc\ge q$.
\end{proof}

\section{A change of partners}
The matching plan groups physical rows so that two designated positions can use one joint code. A query $(i,j;b)$ specifies an ordered list $b$ and two zero-based indices. The entries $b_i,b_j$ occupy the local slots in that order. Among the remaining entries, a label $k\in[18]$ requests a parent position of width $1+((k-1)\bmod 9)$ in blocks of five uses. Larger labels select private components. A private component contributes to the count without consuming a parent position.

For a binary role vector $r$ of the joint code, the two distinguished roles determine the class
\[
 \kappa(r)=
 \begin{cases}
 0&r_i=0,\\
 1&r_i=1,\ r_j=0,\\
 2&r_i=1,\ r_j=1.
 \end{cases}
\]
Thus class zero combines two possible role pairs. A change in the distribution of $r_j$ matters for the class only when $r_i=1$. The remaining roles determine the types of parent requests. For a schematic example, under the revised request in group 35 a vector $(0,1,0,1)$ would give class 1, since $r_1=1$ and $r_0=0$. The third entry would request type $(2,0)$ and the fourth would use private component 39. This is the two-entry rule of~\cite{ah}.
\begin{table}[!ht]
\caption{Joint requests and designated widths}\label{tab:edits}
\centering\footnotesize\setlength{\tabcolsep}{3pt}
\begin{tabular}{@{}cllc@{}}
\toprule
Group & Previous query & Revised query & Local widths\\
\midrule
35 & $(1,0;6,8,13,40)$ & $(1,0;6,8,2,39)$ & $(8,6)$\\
43 & $(2,1;49,7,9)$   & $(1,0;7,9,1,39)$ & $(9,7)$\\
\bottomrule
\end{tabular}
\end{table}
Table~\ref{tab:edits} lists the substitutions. Group 35 covers rows $495,496,1664,4272$ and group 43 covers $522,523,1682,4290$. The other 44 joint requests are unchanged.

\subsection*{Group 35} The local positions still read $8,6$. The parent request moves from pool 13 to pool 2, reducing its width from four blocks to two. Private label 40 of width 12 gives way to label 39 of width 13.

\subsection*{Group 43} Reading positions $2,1$ in the old list gives $9,7$. Reading positions $1,0$ in the revised list gives the same pair. A new width-one request goes to pool 1 and private width falls from 14 to 13. The four-entry query therefore changes the parent demand even though both designated widths agree.

\subsection{Search and reoptimization}
We retained the 202-node construction, the private library and the 46 groups. We ranked alternative partners using the marginal values of the three classes at the preceding solution. With ordinary policies fixed, the recorded rebalanced trial reached only about $3.258851316$~\cite{data}. That observation is a search diagnostic. It has no role in the proof.

We then reoptimized ordinary policies by linear programming and solved the 72 nonlinear equations for the price and multiplier vectors. The final plan uses 77 ordinary policies. The comparison is between complete plans. It does not isolate the contribution of either edit or establish optimality of the search.

\section{An integer certificate for the revised plan}
A type $v=(k,a)$ records a pool $1\le k\le18$ and a role $a\in\{0,1\}$. A left signature $s$ lists the types offered by a row. The exported table has one empty signature, 36 singletons and 258 pairs. Write $m_v(s)$ for the number of occurrences of $v$. The local enumeration returns an integer mass $V_s$ and demand totals $D_{s,v}$. Each choice contributes its weight to the mass and that weight times its number of requests of type $v$ to the demand.

Put $Q=10^{30}$ and $G=10^{45}$. The stored vectors $x,u$ have 36 entries each. The prices are $p_v=x_v/Q$. Using a common basis term $b$ and positive offset magnitudes $e_v$ from the exact linear solve, the checker forms
\[
 c_s=\Big(b-\sum_{v\in s}e_v\Big) Q^{2-|s|}\prod_{v\in s}u_v,\qquad
 Z=\sum_s c_sV_s.
\]
All products over signatures include repetitions. For the empty signature, $c_\varnothing=bQ^2$. Supply and demand must agree separately for every type,
\begin{equation}\label{bal}
 B_v:=\sum_s c_sV_s m_v(s)=\sum_s c_sD_{s,v}>0 .
\end{equation}
Let $f_{k,a}=B_{k,a}/(B_{k,0}+B_{k,1})$ be the role frequency within a pool. The degree-six normalization in the bilateral checker gives the gain factor
\begin{equation}\label{gain}
 R_s=\frac{Z}{c_sG^6}\prod_{v\in s}\frac{f_v}{p_v}.
\end{equation}
For example $R_{(v)}/R_\varnothing=(c_\varnothing/c_{(v)}) f_v/p_v$. Even an unchanged local query can have a different gain when reoptimization changes the role frequencies.
\begin{prop}\label{cert}
For the revised exported data, all 36 equations \eqref{bal} hold and
\[
 \min_s\lfloor 10^{35}(R_s-1)\rfloor=104119154380185826751050.
\]
Consequently $\sum_s(c_sV_s/Z)\log R_s>10^{-13}$.
\end{prop}
\begin{proof}
The finite check in~\cite{data} sums the two sides of \eqref{bal} independently. To reproduce the gain check form
\[
 A_s=Z\prod_{v\in s}QB_v,\qquad
 H_s=c_sG^6\prod_{(k,a)\in s}(B_{k,0}+B_{k,1})x_{k,a}.
\]
Integer division of $10^{35}(A_s-H_s)$ by $H_s$ gives the reported floors, with the minimum at $\varnothing$. All denominators are positive. The minimum exceeds $10^{23}$, so $\log R_s>\log(1+10^{-12})>10^{-13}$ by $\log(1+y)\ge y/(1+y)$ for $y>0$. The weights sum to one.
\end{proof}

\section{A higher target with smaller local gains}
The target $t$ is the candidate growth factor used to value a code. The relative gain $R_s-1$ measures the slack of an internal inequality evaluated at that target. The distinction is visible in the two archived certificates.
\begin{table}[!ht]
\caption{Targets and scaled relative gain floors}\label{tab:gains}
\centering\footnotesize\setlength{\tabcolsep}{4pt}
\begin{tabular}{@{}lcc@{}}
\toprule
& Previous plan & Revised plan\\
\midrule
Target & $\prev$ & $\tar$\\
Minimum & $1.071975$ & $1.041192$\\
Median & $1.160838$ & $1.047683$\\
Maximum & $1.208072$ & $1.052028$\\
\bottomrule
\end{tabular}

\end{table}
For each plan, sort the 295 values
$g_s=\lfloor 10^{35}(R_s-1)\rfloor/10^{23}$ independently.
Table~\ref{tab:gains} reports their order statistics rounded to six decimal places. Fig.~\ref{fig:gains} shows all ranks.
\begin{figure}[!ht]
\centering
\begin{tikzpicture}[x=6.45cm,y=1.65cm,font=\footnotesize]
\foreach \y/\v in {0/1.00,.5/1.05,1/1.10,1.5/1.15,2/1.20}{
\draw[thin] (0,\y)--++(-.018,0) node[left]{$\v$};}
\foreach \x/\k in {0/1,.2517/75,.5/148,.7483/221,1/295}{
\draw[thin] (\x,0)--++(0,-.06) node[below]{$\k$};}
\draw (0,2.2)--(0,0)--(1,0);
\input{curves.tex}
\node at (.28,1.89){Previous};
\node at (.69,.23){Revised};
\node at (.5,-.45){Signature rank};
\node[rotate=90] at (-.175,1.12){Scaled gain floor};
\end{tikzpicture}
\caption{Ordered gain floors at each plan's own target. The horizontal axis lies at the required margin of $1.00$. Equal ranks need not represent the same signature.}
\label{fig:gains}
\end{figure}
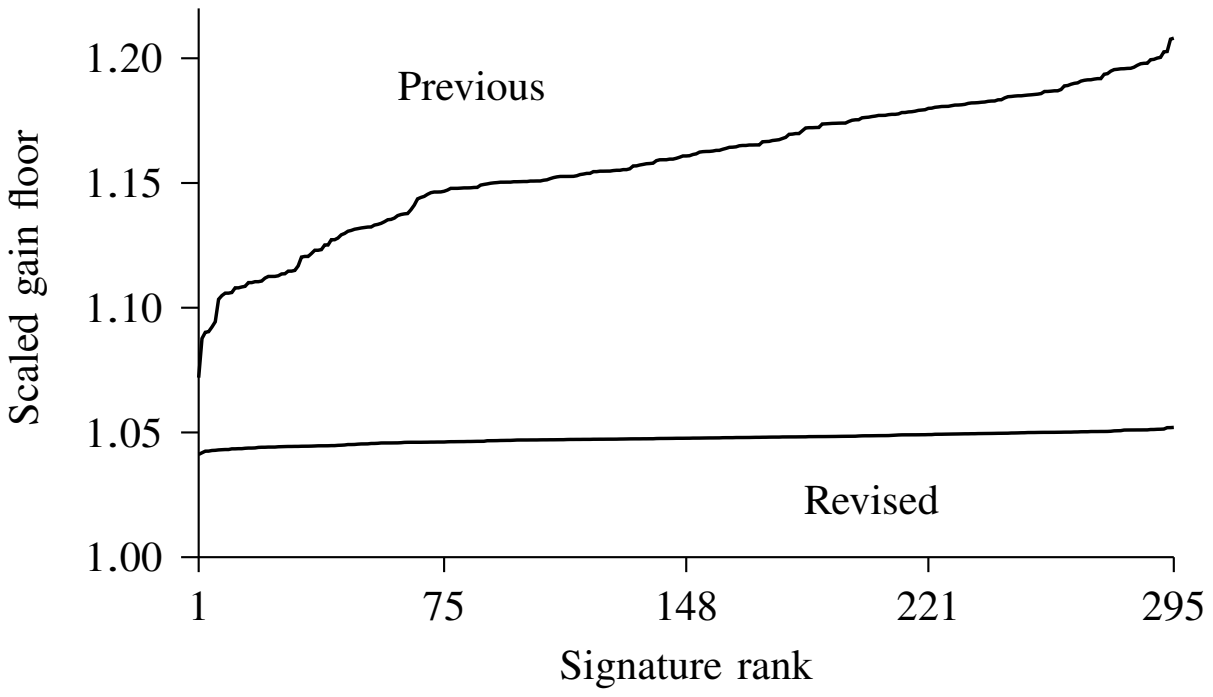
\begin{prop}
At their respective targets, every revised relative gain is strictly smaller than every previous relative gain.
\end{prop}
\begin{proof}
Write $L$ for the previous minimum floor and $U$ for the revised maximum floor. Reading the two integer arrays gives
\begin{align*}
 L&=107197470559239419888897,\\
 U&=105202766864478135663068.
\end{align*}
For any old signature $s$ and revised signature $r$, the difference of their relative gains is strictly greater than $(L-U-1)10^{-35}>0$. The subtraction of one allows for the discarded fraction in the upper floor. No correspondence between rows is needed.
\end{proof}
The target increase is exactly $11601573/10^{17}$. Both arrays clear the same test. Ranking the plans by minimum surplus at their own targets would reverse the ordering by target. A comparison of the structural edits alone would require evaluating the plans at a common target with a specified rebalancing rule. These data do not establish such a comparison.

\section{The step from local counts to capacity}
Balance allows one to pair requests with offered positions of the same type. A count of pairings alone can overcount codewords. In particular, two schedules may describe the same choice of letters. The finite realization argument of~\cite{ah} controls losses when forming a separated family. We state the precise sufficient estimate used in the Lean reduction so that its application to the changed requests can be examined independently.

Set $t=\tar$, $h=10^{24}$, $F=10^{80}$ and $S=NF^h$. Let $N\ge10^{100}$, $0\le P\le10^{30}$, $0<\sigma\le333$ and $0\le D\le2100$. Here $P$ bounds the counting complexity, $D$ bounds the width cost, and $\sigma$ enters the boundary penalty. Put $M=10^{40}$ and
\[
 \ell(D,t)=\frac{\log19+147458D\log t+147456(1+\log(1+2M))}{M}.
\]
\begin{prop}[Conditional capacity bound]\label{conditional}
Suppose a finite probability space of schedules $\omega$ gives finite separated partial families $\mathcal P_\omega$ of a common length $n\ge1$ with
\begin{align}
 \log\mathbb E W_{\mathcal P_\omega}(t)
 &\ge (h-1)S\big[\log(1+10^{-12})-\ell(D,t)\big]\notag\\
 &\quad -S(\log\sigma+4D\log t)-2PMF^h\log(S+1).\label{count}
\end{align}
Then $\capc>\tar$.
\end{prop}
\begin{proof}
Divide the right side by $S$. Since $t<4$, $\log t<2$ and $\log(1+2M)<100$, we have $\ell(D,t)<10^{-30}$. The first term after division exceeds $9\times10^{10}$ by the logarithmic bound in Proposition~\ref{cert}. The boundary penalty is less than $17000$. For the remaining penalty use
\[
 \frac{2PM}{N}\log(S+1)
 \le 2\cdot10^{70}\frac{\log(2N)+80h\log10}{N}<1.
\]
Indeed the quotient decreases for $N\ge10^{100}$ and the bound holds at that endpoint. Thus the expected weight exceeds one. Some schedule has weight greater than one, and Lemma~\ref{conversion} applies.
\end{proof}
\subsection*{Scope of the proposed bound}
The replay reports $P^*=5\,852\,148$ and a numerical lower estimate of approximately $9.9999988227\times10^{10}$ for the normalized log weight. Proposition~\ref{conditional} proves positivity directly under \eqref{count}. To justify the proposed bound one must also establish that the schedules generated by this plan are separated and obey \eqref{count}. The upstream paper treats specific earlier plans. Applying its counting argument to the revised plan is the substantive dependency still requiring independent review. The integer check in Proposition~\ref{cert} alone cannot supply that argument.

\section{Formal verification in Lean 4}\label{sec:lean}
\begin{figure}[!ht]
\centering
\begin{tikzpicture}[font=\footnotesize,>=stealth,
 block/.style={draw,line width=.45pt,align=center,minimum height=9mm,inner sep=3pt},
 link/.style={->,line width=.45pt}]
\node (ext) at (0,0) {External extraction from the matching plan};
\node[block,minimum width=36mm] (sep) at (-1.98,-1.12)
 {Component safety\\and pair separation};
\node[block,minimum width=36mm] (bal) at (1.98,-1.12)
 {Integer balances\\and gain floors};
\node[block,minimum width=36mm] (log) at (1.98,-2.46)
 {Weighted\\logarithmic margin};
\node[block,dashed,minimum width=75.6mm] (gap) at (0,-3.94)
 {Open step: construct separated partial codes\\and prove the expected-weight estimate~\eqref{count}};
\node[block,minimum width=75.6mm] (imp) at (0,-5.48)
 {Verified implication (Proposition~\ref{conditional})\\
 Separated families satisfying~\eqref{count} imply $\capc>t$};
\draw[link,dotted] (-1.98,-.23) -- (sep);
\draw[link,dotted] (1.98,-.23) -- (bal);
\draw[link] (bal) -- (log);
\draw[link,dashed] (sep.south) -- (sep.south |- gap.north);
\draw[link,dashed] (log.south) -- (log.south |- gap.north);
\draw[link,dashed] (gap) -- (imp);
\end{tikzpicture}
\caption{Proof obligations for the revised target. Solid boxes denote Lean theorems. Dotted arrows show external data transfer. Dashed lines mark the missing argument connecting the finite checks to the hypotheses of the final theorem.}
\label{fig:lean}
\end{figure}
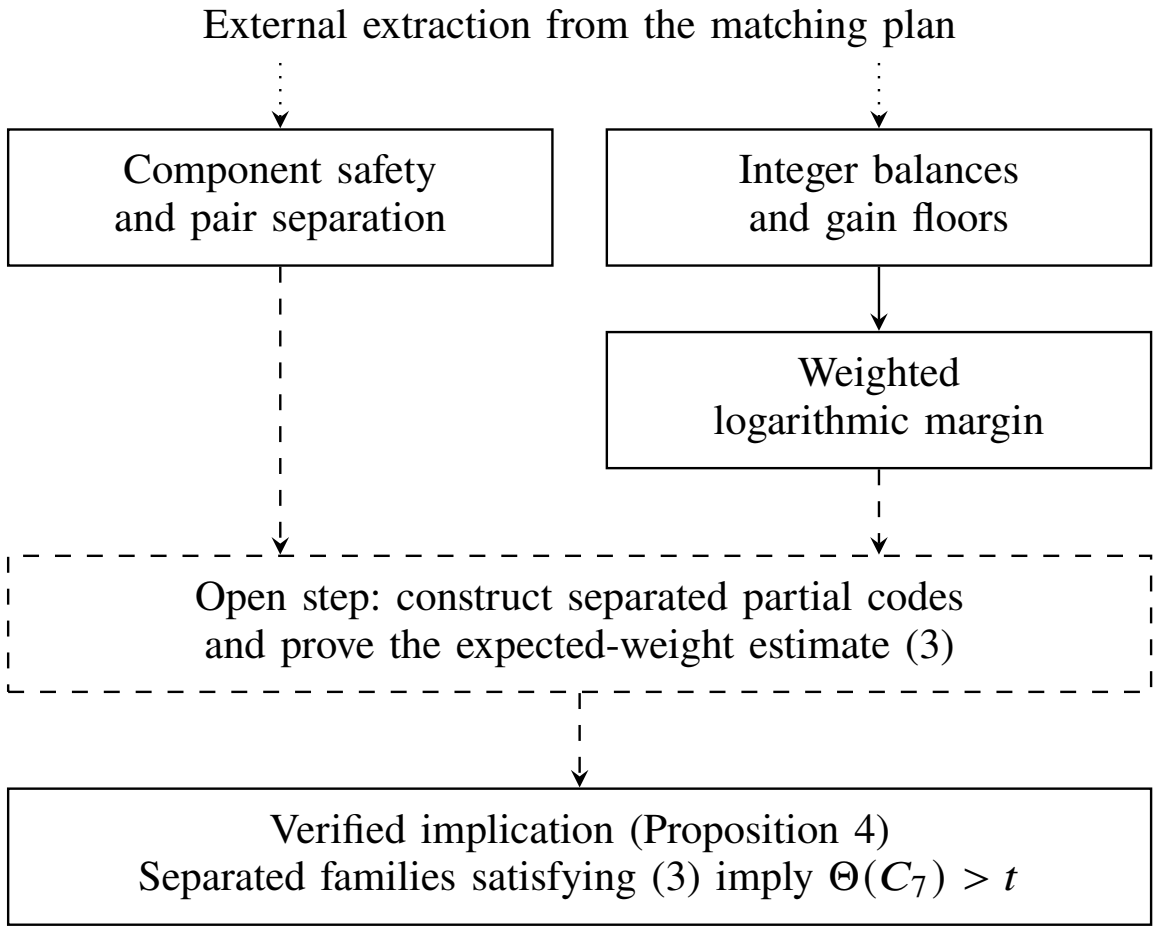

A proof assistant checks a precise mathematical statement, including its hypotheses. Buys, Polak and Zuiddam~\cite[Sec.~4]{bpz} formalize their capacity bounds by giving explicit data for seven base tuples and proving their validity. Our \href{\repo/C7Lean}{Lean 4.36.0 supplement}~\cite{data} distinguishes three results. It proves a five-use bound, checks finite data for the revised plan, and proves a conditional implication for the larger target. Figure~\ref{fig:lean} shows where the last two results still need to be connected.

\subsection{An unconditional five-use bound}
The theorem \texttt{Seven.Five.rate} establishes
\[
 \capc\ge 367^{1/5}.
\]
It uses the explicit five-letter words from the base construction supplied by Buys, Polak and Zuiddam. For every pair of distinct messages, the proof identifies a coordinate where their symbols are distinct and nonadjacent. Thus all 367 messages can be distinguished. Taking the fifth root gives the bound directly from the definition of capacity. This argument requires no assumptions about the matching plan.

\subsection{Separation of the exported components}
The larger construction reuses component codes. To check them, an external program exports the components and a list of pairs that must be distinguishable. The theorem \texttt{Seven.Dag.certificate} proves safety for all 202 exported nodes and separation for the 207 listed pairs of roots. It also verifies that the components account for 987 internal comparisons. The distinction between a list and its coverage matters here. A proof for each listed pair leaves open whether all comparisons needed by the scheduling rules have been included.

\subsection{Integer arithmetic and the logarithmic margin}
The theorem \texttt{Shannon.Balance.certificate} checks that the 295 signatures are distinct, that the multiplicities and row weights are positive, and that the weights sum to $Z$. It also checks positive supply and equal demand for each of the 36 types in~\eqref{bal}.

For a concrete example of the arithmetic, let $\gamma_s$ denote the \emph{integer} floor before the scaling used in Fig.~\ref{fig:gains}. With $K=10^{35}$ and $R_s=A_s/H_s$, the kernel checks $H_s>0$ and
\[
 (K+\gamma_s)H_s\le K A_s<(K+\gamma_s+1)H_s .
\]
Dividing by $H_s$ and subtracting $K$ traps $K(R_s-1)$ in the unit interval $[\gamma_s,\gamma_s+1)$. Both endpoints matter. The lower inequality certifies a margin, while the strict upper inequality proves that the reported floor is exact. Lean also verifies that the minimum in Proposition~\ref{cert} is attained.

The \href{https://github.com/geekymode/shannon_capacity_graph_c7/blob/76765221e3b5dae32a3b039676381d6d0dfdece1/C7Lean/verified.log}{axiom report} lists no axioms for this integer certificate. The real-valued result named \texttt{Shannon.Balance.weighted\_margin} uses the standard axioms of propositional extensionality, choice and quotient soundness. It establishes
\[
 \sum_s c_sV_s\log R_s\ \ge\ Z\,10^{-13}.
\]
This is the weak inequality sufficient for the formalized margin calculation. The direct argument in Proposition~\ref{cert} also gives strictness.

\subsection{What remains to be proved}
The theorem \texttt{Seven.of\_matching\_count} takes as input a finite probability distribution on schedules, a separated partial code for each schedule, the parameter bounds of Section~VI and the estimate~\eqref{count}. The proof bounds the finite losses, selects a schedule of weight greater than one by averaging, and applies the conversion argument of Lemma~\ref{conversion}.

The missing step concerns the distribution itself. A sum over rows weights local choices, whereas~\eqref{count} concerns complete schedules. One must show how the choices fit together, prove separation for the resulting words, and account for repeated choices when computing the expected weight. Until this step is supplied, the stronger bound remains conditional in Lean.

\section{Reproduction and conclusion}
The research snapshot~\cite{data} contains the plans, certificates, checker entry points and Lean sources. From its root, run
\begin{verbatim}
sh matching-coupled-9a/replay.sh
cd C7Lean
lake exe cache get
lake build
\end{verbatim}
The first command requires Python 3.11 or later, a C11 compiler and the archive utilities listed in the repository. It downloads a digest-pinned upstream archive. A local copy can instead be supplied as the first argument. The replay regenerated the certificate byte for byte and ran the pairwise and block-expansion audits. The latter expanded $420\,168$ positive coarse choices into $5\,851\,852$ choices, checking 36 equalities and 21 direct inequalities.

The script \texttt{plot.py} generates the coordinates for Fig.~\ref{fig:gains} from the archived gains. The accompanying script \texttt{compare.py} reproduces Table~\ref{tab:gains} from copies of the two \texttt{proof.json} files in \texttt{matching-9a} and \texttt{matching-coupled-9a}. It reads the stored floors. The separate replay computes the revised floors from the plan.

\subsection*{Conclusion}
The revised plan changes which parent positions two joint codes consume while preserving the widths visible to their local slots. The exact comparison suggests a practical search criterion. After rebalancing, compare feasible targets and record the remaining slack separately. The next proof task is to link the scheduled choices to the separated families in \eqref{count}, including multiplicities when choices repeat.

\subsection*{Acknowledgments and disclosure}
The construction and replay rely on the matching framework and verification software in~\cite{ah}. OpenAI Codex assisted with the search, optimization, checks, and Lean development. The model label observed in the interface was GPT-6.3-Astra.

\end{document}

%% file: curves.tex
\draw[line width=.65pt] plot coordinates {
(0.000000,0.7197471)
(0.003401,0.8767191)
(0.006803,0.9014509)
(0.010204,0.9041150)
(0.013605,0.9226619)
(0.017007,0.9437279)
(0.020408,1.0336911)
(0.023810,1.0486608)
(0.027211,1.0584229)
(0.030612,1.0584229)
(0.034014,1.0610870)
(0.037415,1.0796339)
(0.040816,1.0796339)
(0.044218,1.0831547)
(0.047619,1.0858189)
(0.051020,1.1006999)
(0.054422,1.1006999)
(0.057823,1.1043658)
(0.061224,1.1043658)
(0.064626,1.1070299)
(0.068027,1.1187112)
(0.071429,1.1254317)
(0.074830,1.1254317)
(0.078231,1.1255768)
(0.081633,1.1280959)
(0.085034,1.1353400)
(0.088435,1.1362240)
(0.091837,1.1466428)
(0.095238,1.1466428)
(0.098639,1.1496742)
(0.102041,1.1677087)
(0.105442,1.2030397)
(0.108844,1.2056328)
(0.112245,1.2056328)
(0.115646,1.2173227)
(0.119048,1.2303647)
(0.122449,1.2303647)
(0.125850,1.2330288)
(0.129252,1.2515757)
(0.132653,1.2515757)
(0.136054,1.2726417)
(0.139456,1.2726417)
(0.142857,1.2794642)
(0.146259,1.2923120)
(0.149660,1.2977126)
(0.153061,1.3066462)
(0.156463,1.3098637)
(0.159864,1.3146710)
(0.163265,1.3170438)
(0.166667,1.3197079)
(0.170068,1.3215670)
(0.173469,1.3234056)
(0.176871,1.3237425)
(0.180272,1.3313780)
(0.183673,1.3340421)
(0.187075,1.3382549)
(0.190476,1.3447301)
(0.193878,1.3525891)
(0.197279,1.3541274)
(0.200680,1.3593208)
(0.204082,1.3692659)
(0.207483,1.3736550)
(0.210884,1.3761673)
(0.214286,1.3775746)
(0.217687,1.3928372)
(0.221088,1.4112941)
(0.224490,1.4364362)
(0.227891,1.4420583)
(0.231293,1.4463357)
(0.234694,1.4546846)
(0.238095,1.4611680)
(0.241497,1.4638321)
(0.244898,1.4638321)
(0.248299,1.4642538)
(0.251701,1.4668357)
(0.255102,1.4716430)
(0.258503,1.4785390)
(0.261905,1.4785390)
(0.265306,1.4785880)
(0.268707,1.4794165)
(0.272109,1.4803776)
(0.275510,1.4803776)
(0.278912,1.4807145)
(0.282313,1.4820806)
(0.285714,1.4823790)
(0.289116,1.4915676)
(0.292517,1.4942317)
(0.295918,1.4963749)
(0.299320,1.4990390)
(0.302721,1.5006275)
(0.306122,1.5017021)
(0.309524,1.5032708)
(0.312925,1.5032708)
(0.316327,1.5034450)
(0.319728,1.5034450)
(0.323129,1.5051094)
(0.326531,1.5051094)
(0.329932,1.5054463)
(0.333333,1.5059349)
(0.336735,1.5059349)
(0.340136,1.5077735)
(0.343537,1.5077735)
(0.346939,1.5081104)
(0.350340,1.5081104)
(0.353741,1.5110994)
(0.357143,1.5127786)
(0.360544,1.5175859)
(0.363946,1.5216935)
(0.367347,1.5244818)
(0.370748,1.5262379)
(0.374150,1.5263205)
(0.377551,1.5263205)
(0.380952,1.5264339)
(0.384354,1.5266574)
(0.387755,1.5290980)
(0.391156,1.5338446)
(0.394558,1.5358313)
(0.397959,1.5384954)
(0.401361,1.5386519)
(0.404762,1.5455478)
(0.408163,1.5455478)
(0.411565,1.5473864)
(0.414966,1.5473864)
(0.418367,1.5476450)
(0.421769,1.5477233)
(0.425170,1.5498092)
(0.428571,1.5509698)
(0.431973,1.5509698)
(0.435374,1.5536339)
(0.438776,1.5536339)
(0.442177,1.5570423)
(0.445578,1.5682661)
(0.448980,1.5687109)
(0.452381,1.5721808)
(0.455782,1.5745410)
(0.459184,1.5772051)
(0.462585,1.5781083)
(0.465986,1.5795039)
(0.469388,1.5895572)
(0.472789,1.5929980)
(0.476190,1.5932468)
(0.479592,1.5932468)
(0.482993,1.5956621)
(0.486395,1.5957520)
(0.489796,1.5990303)
(0.493197,1.6033077)
(0.496599,1.6083779)
(0.500000,1.6083779)
(0.503401,1.6094422)
(0.506803,1.6142090)
(0.510204,1.6168180)
(0.513605,1.6237621)
(0.517007,1.6256208)
(0.520408,1.6264262)
(0.523810,1.6266264)
(0.527211,1.6280395)
(0.530612,1.6307036)
(0.534014,1.6309024)
(0.537415,1.6352750)
(0.540816,1.6387775)
(0.544218,1.6429984)
(0.547619,1.6435848)
(0.551020,1.6449732)
(0.554422,1.6492506)
(0.557823,1.6504807)
(0.561224,1.6504807)
(0.564626,1.6523194)
(0.568027,1.6523194)
(0.571429,1.6526563)
(0.574830,1.6526563)
(0.578231,1.6652119)
(0.581633,1.6660391)
(0.585034,1.6667672)
(0.588435,1.6703165)
(0.591837,1.6718731)
(0.595238,1.6736439)
(0.598639,1.6784284)
(0.602041,1.6830412)
(0.605442,1.6950571)
(0.608844,1.6959411)
(0.612245,1.6981797)
(0.615646,1.6981797)
(0.619048,1.7093913)
(0.622449,1.7205312)
(0.625850,1.7217509)
(0.629252,1.7217509)
(0.632653,1.7223698)
(0.636054,1.7227067)
(0.639456,1.7364759)
(0.642857,1.7371599)
(0.646259,1.7380439)
(0.649660,1.7389985)
(0.653061,1.7393354)
(0.656463,1.7398826)
(0.659864,1.7402079)
(0.663265,1.7402195)
(0.666667,1.7465292)
(0.670068,1.7514941)
(0.673469,1.7533327)
(0.676871,1.7536696)
(0.680272,1.7612077)
(0.683673,1.7627568)
(0.687075,1.7638719)
(0.690476,1.7664142)
(0.693878,1.7682301)
(0.697279,1.7709721)
(0.700680,1.7709721)
(0.704082,1.7712610)
(0.707483,1.7739251)
(0.710884,1.7752495)
(0.714286,1.7752495)
(0.717687,1.7770399)
(0.721088,1.7824188)
(0.724490,1.7825929)
(0.727891,1.7848589)
(0.731293,1.7857429)
(0.734694,1.7878744)
(0.738095,1.7911461)
(0.741497,1.7924721)
(0.744898,1.7938102)
(0.748299,1.7991931)
(0.751701,1.7999704)
(0.755102,1.8034847)
(0.758503,1.8048596)
(0.761905,1.8066983)
(0.765306,1.8070352)
(0.768707,1.8073247)
(0.772109,1.8099888)
(0.775510,1.8123571)
(0.778912,1.8126062)
(0.782313,1.8135380)
(0.785714,1.8152703)
(0.789116,1.8191427)
(0.792517,1.8209813)
(0.795918,1.8213182)
(0.799320,1.8221839)
(0.802721,1.8237392)
(0.806122,1.8247022)
(0.809524,1.8273663)
(0.812925,1.8285357)
(0.816327,1.8288451)
(0.819728,1.8334231)
(0.823129,1.8338173)
(0.826531,1.8410225)
(0.829932,1.8459132)
(0.833333,1.8469158)
(0.836735,1.8484711)
(0.840136,1.8495799)
(0.843537,1.8496017)
(0.846939,1.8511352)
(0.850340,1.8525586)
(0.853741,1.8535770)
(0.857143,1.8548832)
(0.860544,1.8562411)
(0.863946,1.8585353)
(0.867347,1.8668416)
(0.870748,1.8669792)
(0.874150,1.8681268)
(0.877551,1.8695808)
(0.880952,1.8696821)
(0.884354,1.8747880)
(0.887755,1.8891928)
(0.891156,1.8907481)
(0.894558,1.8958540)
(0.897959,1.8995326)
(0.901361,1.9013712)
(0.904762,1.9084177)
(0.908163,1.9116836)
(0.911565,1.9135222)
(0.914966,1.9138445)
(0.918367,1.9164909)
(0.921769,1.9183296)
(0.925170,1.9184709)
(0.928571,1.9358844)
(0.931973,1.9383560)
(0.935374,1.9483886)
(0.938776,1.9545346)
(0.942177,1.9559473)
(0.945578,1.9577859)
(0.948980,1.9581228)
(0.952381,1.9593826)
(0.955782,1.9598161)
(0.959184,1.9641899)
(0.962585,1.9719121)
(0.965986,1.9779872)
(0.969388,1.9798258)
(0.972789,1.9801627)
(0.976190,1.9941257)
(0.979592,1.9956810)
(0.982993,2.0007869)
(0.986395,2.0036463)
(0.989796,2.0256862)
(0.993197,2.0272175)
(0.996599,2.0764386)
(1.000000,2.0807160)
};
\draw[line width=.65pt] plot coordinates {
(0.000000,0.4119154)
(0.003401,0.4185264)
(0.006803,0.4249265)
(0.010204,0.4251374)
(0.013605,0.4276693)
(0.017007,0.4283553)
(0.020408,0.4299791)
(0.023810,0.4307862)
(0.027211,0.4315375)
(0.030612,0.4315375)
(0.034014,0.4342803)
(0.037415,0.4342803)
(0.040816,0.4349662)
(0.044218,0.4349662)
(0.047619,0.4365901)
(0.051020,0.4373972)
(0.054422,0.4373972)
(0.057823,0.4379376)
(0.061224,0.4400434)
(0.064626,0.4406804)
(0.068027,0.4406804)
(0.071429,0.4413664)
(0.074830,0.4413664)
(0.078231,0.4413818)
(0.081633,0.4425856)
(0.085034,0.4429902)
(0.088435,0.4434232)
(0.091837,0.4437973)
(0.095238,0.4437973)
(0.098639,0.4441091)
(0.102041,0.4441091)
(0.105442,0.4446743)
(0.108844,0.4447951)
(0.112245,0.4448851)
(0.115646,0.4452024)
(0.119048,0.4457330)
(0.122449,0.4464189)
(0.125850,0.4465401)
(0.129252,0.4465401)
(0.132653,0.4466544)
(0.136054,0.4472260)
(0.139456,0.4472260)
(0.142857,0.4483659)
(0.146259,0.4488499)
(0.149660,0.4496570)
(0.153061,0.4514961)
(0.156463,0.4514961)
(0.159864,0.4518134)
(0.163265,0.4530545)
(0.166667,0.4538995)
(0.170068,0.4540218)
(0.173469,0.4542189)
(0.176871,0.4557973)
(0.180272,0.4558729)
(0.183673,0.4564832)
(0.187075,0.4578060)
(0.190476,0.4578962)
(0.193878,0.4578962)
(0.197279,0.4579545)
(0.200680,0.4581071)
(0.204082,0.4582135)
(0.207483,0.4589142)
(0.210884,0.4601623)
(0.214286,0.4605105)
(0.217687,0.4606328)
(0.221088,0.4606328)
(0.224490,0.4606390)
(0.227891,0.4606390)
(0.231293,0.4608299)
(0.234694,0.4609563)
(0.238095,0.4613249)
(0.241497,0.4613249)
(0.244898,0.4615884)
(0.248299,0.4615977)
(0.251701,0.4616422)
(0.255102,0.4624839)
(0.258503,0.4629488)
(0.261905,0.4629488)
(0.265306,0.4631449)
(0.268707,0.4632661)
(0.272109,0.4633109)
(0.275510,0.4637559)
(0.278912,0.4637559)
(0.282313,0.4640732)
(0.285714,0.4644040)
(0.289116,0.4644170)
(0.292517,0.4645655)
(0.295918,0.4667733)
(0.299320,0.4669106)
(0.302721,0.4670329)
(0.306122,0.4672300)
(0.309524,0.4677881)
(0.312925,0.4679518)
(0.316327,0.4681994)
(0.319728,0.4682087)
(0.323129,0.4688840)
(0.326531,0.4696534)
(0.329932,0.4697559)
(0.333333,0.4697756)
(0.336735,0.4697756)
(0.340136,0.4699219)
(0.343537,0.4699727)
(0.346939,0.4699727)
(0.350340,0.4703393)
(0.353741,0.4704616)
(0.357143,0.4704616)
(0.360544,0.4706587)
(0.363946,0.4706587)
(0.367347,0.4708171)
(0.370748,0.4709656)
(0.374150,0.4710150)
(0.377551,0.4716267)
(0.380952,0.4719632)
(0.384354,0.4719632)
(0.387755,0.4720855)
(0.391156,0.4720855)
(0.394558,0.4722825)
(0.397959,0.4722825)
(0.401361,0.4723127)
(0.404762,0.4727703)
(0.408163,0.4727703)
(0.411565,0.4728926)
(0.414966,0.4728926)
(0.418367,0.4730131)
(0.421769,0.4730896)
(0.425170,0.4730896)
(0.428571,0.4731734)
(0.431973,0.4735599)
(0.435374,0.4737083)
(0.438776,0.4739365)
(0.442177,0.4742458)
(0.445578,0.4743515)
(0.448980,0.4743943)
(0.452381,0.4743991)
(0.455782,0.4745995)
(0.459184,0.4746088)
(0.462585,0.4747437)
(0.465986,0.4747437)
(0.469388,0.4755553)
(0.472789,0.4758697)
(0.476190,0.4759161)
(0.479592,0.4760181)
(0.482993,0.4761560)
(0.486395,0.4763220)
(0.489796,0.4766021)
(0.493197,0.4766768)
(0.496599,0.4766768)
(0.500000,0.4768252)
(0.503401,0.4768849)
(0.506803,0.4773422)
(0.510204,0.4773515)
(0.513605,0.4774151)
(0.517007,0.4776440)
(0.520408,0.4778460)
(0.523810,0.4780282)
(0.527211,0.4780375)
(0.530612,0.4781721)
(0.534014,0.4782259)
(0.537415,0.4788987)
(0.540816,0.4790330)
(0.544218,0.4790648)
(0.547619,0.4790648)
(0.551020,0.4795847)
(0.554422,0.4796520)
(0.557823,0.4796613)
(0.561224,0.4797508)
(0.564626,0.4798336)
(0.568027,0.4801578)
(0.571429,0.4804592)
(0.574830,0.4804684)
(0.578231,0.4807993)
(0.581633,0.4808438)
(0.585034,0.4812085)
(0.588435,0.4813355)
(0.591837,0.4813746)
(0.595238,0.4813746)
(0.598639,0.4820156)
(0.602041,0.4820275)
(0.605442,0.4821497)
(0.608844,0.4821817)
(0.612245,0.4821817)
(0.615646,0.4823468)
(0.619048,0.4824436)
(0.622449,0.4824676)
(0.625850,0.4832747)
(0.629252,0.4832747)
(0.632653,0.4833659)
(0.636054,0.4834881)
(0.639456,0.4834959)
(0.642857,0.4835420)
(0.646259,0.4836852)
(0.649660,0.4838434)
(0.653061,0.4839627)
(0.656463,0.4842280)
(0.659864,0.4844569)
(0.663265,0.4845697)
(0.666667,0.4846920)
(0.670068,0.4847740)
(0.673469,0.4848891)
(0.676871,0.4858518)
(0.680272,0.4864446)
(0.683673,0.4866584)
(0.687075,0.4866589)
(0.690476,0.4867807)
(0.693878,0.4869777)
(0.697279,0.4871865)
(0.700680,0.4872723)
(0.704082,0.4873087)
(0.707483,0.4875058)
(0.710884,0.4883176)
(0.714286,0.4890545)
(0.717687,0.4898961)
(0.721088,0.4903499)
(0.724490,0.4904544)
(0.727891,0.4904722)
(0.731293,0.4905649)
(0.734694,0.4905737)
(0.738095,0.4906693)
(0.741497,0.4908571)
(0.744898,0.4909241)
(0.748299,0.4913850)
(0.751701,0.4914389)
(0.755102,0.4926388)
(0.758503,0.4927773)
(0.761905,0.4928447)
(0.765306,0.4931319)
(0.768707,0.4933248)
(0.772109,0.4935998)
(0.775510,0.4937905)
(0.778912,0.4939811)
(0.782313,0.4942858)
(0.785714,0.4945581)
(0.789116,0.4945673)
(0.792517,0.4949286)
(0.795918,0.4949486)
(0.799320,0.4954547)
(0.802721,0.4955875)
(0.806122,0.4957557)
(0.809524,0.4959096)
(0.812925,0.4960698)
(0.816327,0.4962734)
(0.819728,0.4965979)
(0.823129,0.4967167)
(0.826531,0.4968546)
(0.829932,0.4969738)
(0.833333,0.4977851)
(0.836735,0.4978973)
(0.840136,0.4981974)
(0.843537,0.4987044)
(0.846939,0.4988834)
(0.850340,0.4995973)
(0.853741,0.4997166)
(0.857143,0.4997614)
(0.860544,0.5000608)
(0.863946,0.5002833)
(0.867347,0.5004015)
(0.870748,0.5004025)
(0.874150,0.5005072)
(0.877551,0.5005279)
(0.880952,0.5007578)
(0.884354,0.5009214)
(0.887755,0.5012138)
(0.891156,0.5013143)
(0.894558,0.5013287)
(0.897959,0.5019071)
(0.901361,0.5020264)
(0.904762,0.5027142)
(0.908163,0.5028335)
(0.911565,0.5028377)
(0.914966,0.5036448)
(0.918367,0.5036947)
(0.921769,0.5037040)
(0.925170,0.5038918)
(0.928571,0.5039011)
(0.931973,0.5040714)
(0.935374,0.5047574)
(0.938776,0.5063812)
(0.942177,0.5068016)
(0.945578,0.5071883)
(0.948980,0.5095444)
(0.952381,0.5097722)
(0.955782,0.5098945)
(0.959184,0.5099359)
(0.962585,0.5100581)
(0.965986,0.5100916)
(0.969388,0.5102303)
(0.972789,0.5102552)
(0.976190,0.5117456)
(0.979592,0.5118542)
(0.982993,0.5126613)
(0.986395,0.5129839)
(0.989796,0.5136787)
(0.993197,0.5191836)
(0.996599,0.5193473)
(1.000000,0.5202767)
};